\documentclass[10pt]{article}
\usepackage{geometry}
\usepackage{amsmath,amssymb}
\usepackage{xcolor}
\definecolor{graycolor}{gray}{0.9} 
\usepackage{microtype}
\usepackage{setspace} 
\usepackage[utf8]{inputenc}
\usepackage[english]{babel}
\usepackage{times}
\usepackage{array}
\usepackage{soul}
\usepackage{cite}
\usepackage[numbers,sort&compress]{natbib}
\usepackage{natbib}

\usepackage{titlesec} 
\titleformat {\section} [block] {\raggedright \fontsize{10}{10}\selectfont\bfseries} {\thesection. \space} {0pt} {}
\titlespacing {\section} {0pt} {12pt} {6pt}
\titleformat {\subsection} [block] {\raggedright \fontsize{10}{10}\selectfont\itshape} {\thesubsection .\space} {0pt} {}
\titlespacing {\subsection} {0pt} {12pt} {6pt}
\titleformat {\subsubsection} [block] {\raggedright \fontsize{10}{10}\selectfont} {\thesubsubsection .\space} {0pt} {}
\titlespacing {\subsubsection} {0pt} {12pt} {6pt}
\titleformat {\paragraph} [block] {\raggedright \fontsize{10}{10}\selectfont} {} {0pt} {}
\titlespacing {\paragraph} {0pt} {12pt} {6pt}

\usepackage{array} \newcommand{\PreserveBackslash}[1]{\let\temp=\\#1\let\\=\temp}
\newcolumntype{C}[1]{>{\PreserveBackslash\centering}m{#1}}
\newcolumntype{R}[1]{>{\PreserveBackslash\raggedleft}m{#1}}
\newcolumntype{L}[1]{>{\PreserveBackslash\raggedright}m{#1}}
\usepackage{tabularx}
\usepackage{colortbl}
\usepackage{graphicx}
\usepackage{float}
\usepackage[export]{adjustbox}
\usepackage{caption}
\usepackage{fancyhdr} 
\usepackage{amsmath,amssymb,booktabs}
\usepackage{lastpage}
\usepackage{layout}
\usepackage{setspace} 
\usepackage{enumitem}
\usepackage{booktabs}
\usepackage{multirow}
\usepackage{color}
\usepackage{hyperref} 
\hypersetup{
	colorlinks=true,
	linkcolor=blue,
	filecolor=blue,
	urlcolor=black,
	citecolor=cyan,
}
\setcitestyle{open={[},close={]},citesep={,\!},numbers}

\newcommand{\dd}{\mathrm{d}}
\newcommand{\calB}{\mathcal{B}}
\newcommand{\calP}{\mathcal{P}}
\newcommand{\calI}{\mathcal{I}}
\newcommand{\calJ}{\mathcal{J}}
\newcommand{\calE}{\mathcal{E}}
\newcommand{\rh}{r_{\mathrm h}}
\newcommand{\nue}{n_{\mathrm{eff}}}

\soulregister\cite7 
 \soulregister\ref7

\fancypagestyle{firstpage}{
    \setlength{\headsep}{2.2cm}
    
    \setlength{\footskip}{1.5cm}
    \fancyhf{}% clear default for head and foot
    \lhead{\begin{table}[H]
        \centering
        \begin{tabular}{L{2.5cm}C{10cm}C{3.1cm}R{2cm}}
            \includegraphics[scale=0.035]{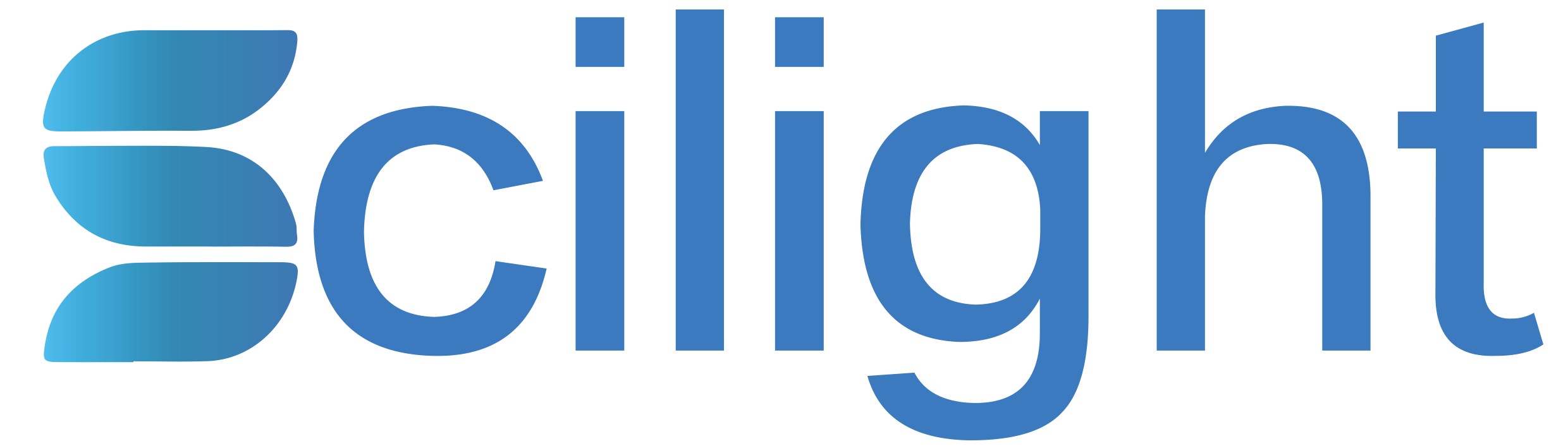} \vspace{-6pt}& \cellcolor{graycolor}\begin{tabular}[c]{@{}c@{}}\textit{International Journal of Gravitation and Theoretical Physics}\\ \href{https://www.sciltp.com/journals/ijgtp}{https://www.sciltp.com/journals/ijgtp}\end{tabular} & \includegraphics[scale=0.014]{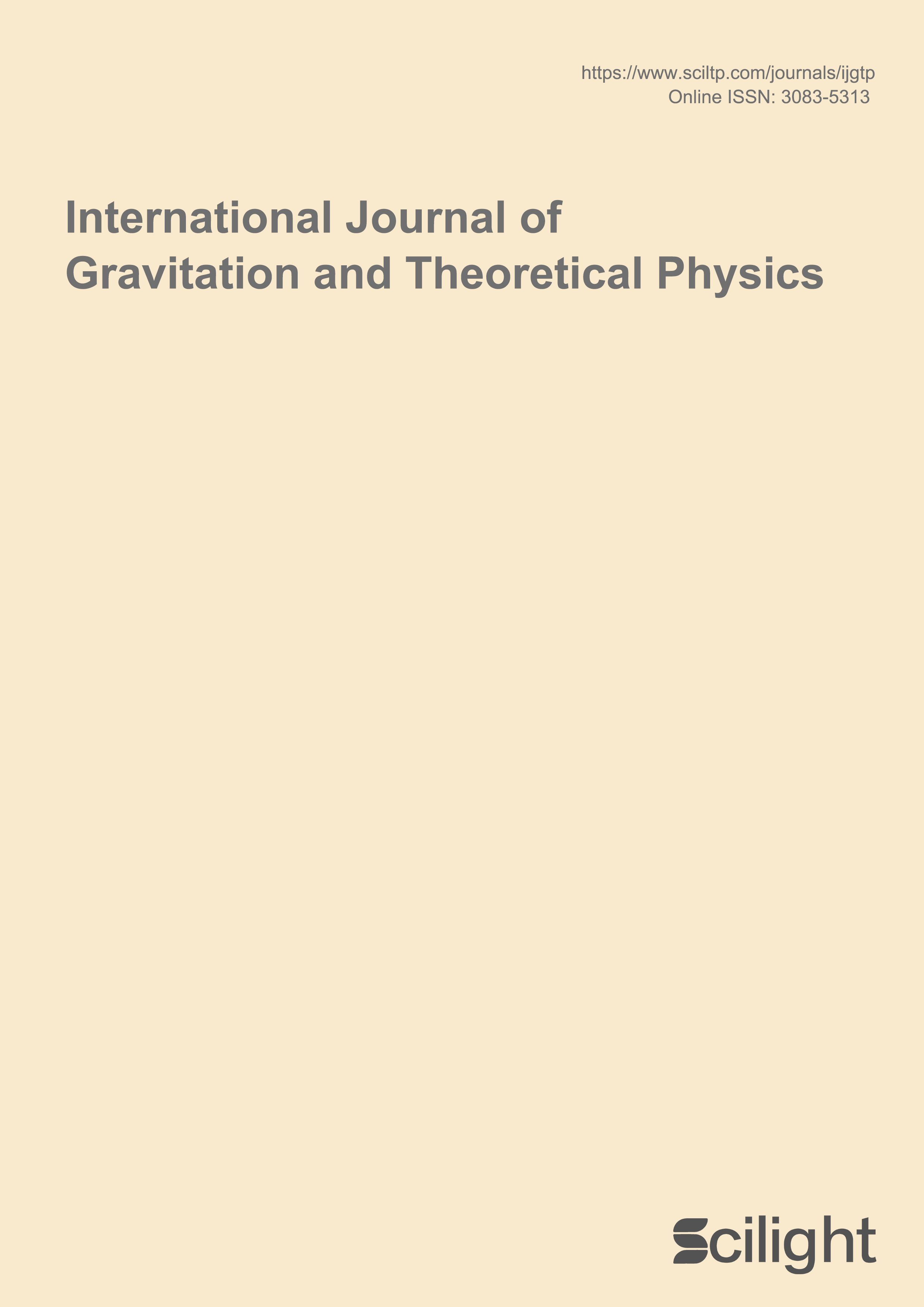} \vspace{-3pt}\\
        \end{tabular}
        \vspace{-22pt}
    \end{table}}
   
    \fancyfoot[C]{
        \vspace{-1.55cm}
        \begin{table}[H]
            \begin{minipage}[c]{0.15\columnwidth}
                \includegraphics[scale=0.5]{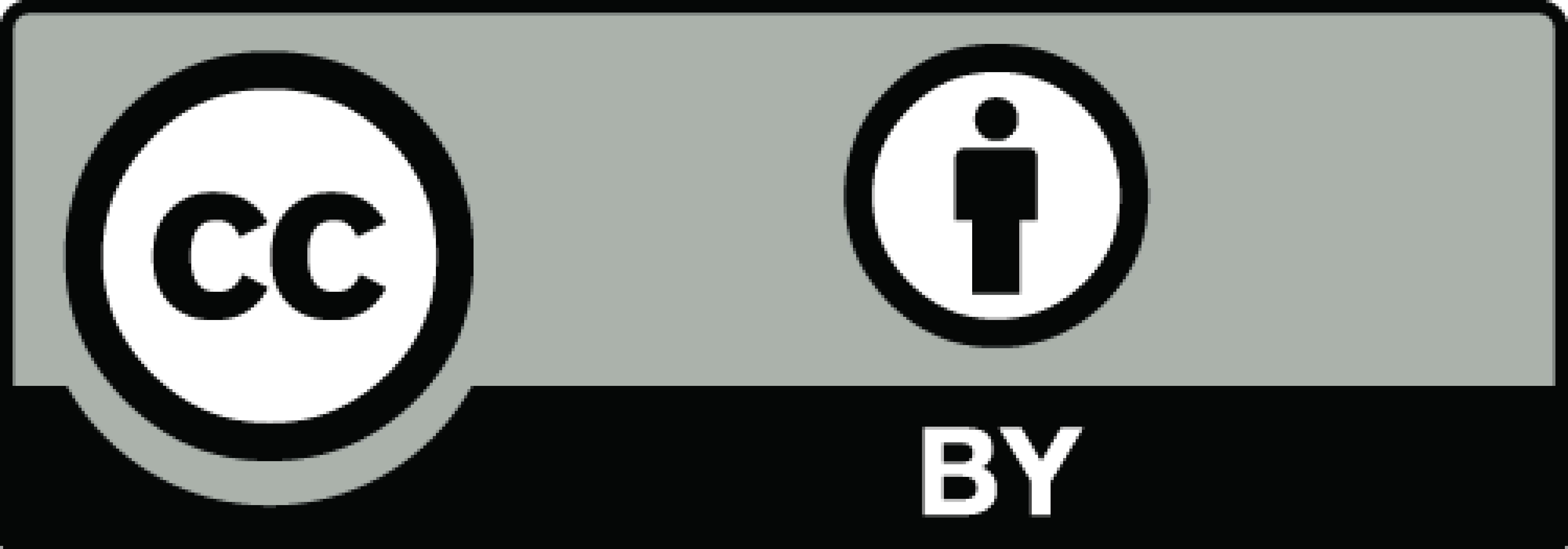} \vspace{1.1pt}
            \end{minipage}
            \hfill
            \begin{minipage}[c]{0.85\columnwidth}
                \scriptsize \textbf{Copyright:} © 2026 by the authors. This is an open access article under the terms and conditions of the Creative Commons Attribution (\mbox{CC BY}) license (\href{https://creativecommons.org/licenses/by/4.0/}{https://creativecommons.org/licenses/by/4.0/}). \\ \textbf{Publisher’s Note:} Scilight stays neutral with regard to jurisdictional claims in published maps and institutional affiliations.
            \end{minipage}
    \end{table}}
    \vspace{-0.55cm}
}

\begin{document}
\newgeometry{left=2.5cm, right=2.5cm, top=1.8cm, bottom=4cm}
	\thispagestyle{firstpage}
%	\linenumbers
	{\noindent \textit{Article}\hfill
\href{https://crossmark.crossref.org/dialog/?doi=10.53941/ijgtp.2026.1000xx\&domain=pdf}{
    \includegraphics[height=1.3em]{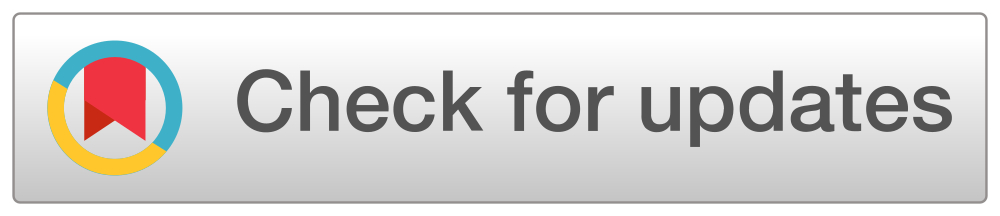} 
    \hspace*{-0.25cm} 
  }}
	\vspace{4pt} \\
	{\fontsize{18pt}{10pt}\textbf{Logarithmic and Noninteger Power-Law Tails of Massless Fields in Scalar-Tensor and Kalb--Ramond Theories}}
	\vspace{16pt} \\
	{\large Mebarek Heddar}
	\vspace{6pt}
	 \begin{spacing}{0.9}
		{\noindent \small
			Laboratory of Photonic Physics and Nano-Materials (LPPNNM), Department of Matter Sciences, University of Biskra,\\ 07000, Algeria; mebarek.heddar@univ-biskra.dz \vspace{6pt}\\
		\footnotesize	\textbf{How To Cite}: Heddar, M. Logarithmic and Noninteger Power-Law Tails of Massless Fields in Scalar-Tensor and Kalb--Ramond Theories. \emph{International Journal of Gravitation and Theoretical Physics} \textbf{2026}, \emph{2}(4), 4. \href{https://doi.org/10.53941/ijgtp.2026.100025}{https://doi.org/10.53941/ijgtp.2026.100025}}\\
	\end{spacing}

\begin{table}[H]
\noindent\rule[0.15\baselineskip]{\textwidth}{0.5pt} 
\begin{tabular}{lp{12cm}}  
 \small 
  \begin{tabular}[t]{@{}l@{}} 
  \footnotesize  Received: 26 November 2026 \\
  \footnotesize  Revised: 23 December 2026 \\
   \footnotesize Accepted: 24 December 2026 \\
  \footnotesize  Published: 28 December 2026
  \end{tabular} &
  \textbf{Abstract:} We derive the late-time behavior of minimally coupled massless scalar
and Maxwell test fields on two static black-hole geometries with slowly
decaying hair: a logarithmic solution of quartic Horndeski scalar--tensor
gravity and a power-law solution supported by a background Kalb--Ramond
antisymmetric tensor field with spontaneous Lorentz-symmetry breaking.
For the logarithmic metric
$f(r)=1-2M/r+(q/r)\ln(r/2M)$, the tortoise coordinate contains a squared
logarithm. Its contribution to the effective potential changes the usual
Schwarzschild tail into $t^{-(2\ell+3)}\ln t$.
We obtain both terms at order $t^{-(2\ell+3)}$, including an explicit
harmonic-number constant, with the spatial amplitude expressed through a
normalized zero-frequency solution. For the scalar monopole that
solution is known exactly, giving a closed Green function at this order.
Positive logarithmic hair can produce a late sign reversal on a
timescale exponentially large in $M/q$.
For $f(r)=1-2M/r+\Upsilon/r^p$, with $0<p<1$, the tail instead
decays as $t^{-(2\ell+p+2)}$. We obtain its leading coefficient
analytically, and the scalar monopole again admits a closed expression.
The Schwarzschild law returns for $p>1$ and a nonzero mass term.
The calculation uses the asymptotic Green-function method. We state separately the assumptions on the initial data, the
nonuniform small-hair limits, and the distinction between test-field
decay and stability of the gravitational theory supporting a metric.\\
\\
  & 
\end{tabular}
\noindent\rule[0.15\baselineskip]{\textwidth}{0.5pt} 
\end{table}

	\section{Introduction}

\label{sec:intro}
The response of a black hole to a small disturbance contains information
about more than its quasinormal frequencies. After the damped ringing has
subsided, a much weaker signal can remain because the outgoing wave has
been scattered by curvature at large distances. For massless fields on
the Schwarzschild background, this late signal obeys the power law first
derived by Price~\cite{Price:1972I,Price:1972II}. At a fixed exterior
radius, a generic compact perturbation of multipole order $\ell$ has
field amplitude proportional to $t^{-(2\ell+3)}$; its dependence on the
initial data was studied further in Ref.~\cite{Gundlach:1993tp}.
The distinction between damped ringing and the final tail is also
transparent in the frequency-domain Green function: isolated poles
describe the ringing, whereas its low-frequency discontinuity produces
the inverse-power decay~\cite{Leaver:1986gd,Andersson:1997,Konoplya:2011qq}.

The physical origin of this decay suggests a natural question. If waves
arriving increasingly late have been scattered increasingly far away,
which changes in the asymptotic geometry can alter the Schwarzschild
law? Ching, Leung, Suen, and Young provided an analytical framework for
answering this question for a broad class of wave
potentials~\cite{Ching:1994bd,Ching:1995tj}. Their calculation treats the
centrifugal potential exactly and relates the remaining large-distance
terms to the small-frequency behavior of the retarded Green function.
It determines not only the decay exponent but also the circumstances
in which the expected leading coefficient vanishes. Such cancellations
are essential when logarithms occur in the potential: a logarithm of
radius need not survive as a logarithm of time.

Schwarzschild provides a familiar example. Expressing its potential in
the tortoise coordinate introduces~a~term
\restoregeometry

\noindent  proportional to
$x^{-3}\ln x$ for $\ell\geq1$, yet the leading tail is a pure power
law~\cite{Ching:1994bd,Ching:1995tj}. Logarithmic terms do occur at higher
orders in the Schwarzschild late-time expansion, as shown by Casals and
Ottewill~\cite{Casals:2015tail}. It is therefore necessary to distinguish
a logarithm multiplying the leading inverse power from one appearing
only in a smaller correction. More generally, the persistence of Price's
law under changes of the black-hole potential and its matter environment
has recently been examined in Ref.~\cite{Rosato:2025tails}.

Here we consider metric corrections that decrease sufficiently slowly
to compete with, or dominate, the Schwarzschild mass term at large
radius. A correction proportional to $\ln r/r$ and one proportional to
$r^{-p}$ with $0<p<1$ both tend to zero, but neither is asymptotically
smaller than $M/r$. The analysis of
Refs.~\cite{Ching:1994bd,Ching:1995tj} then suggests two distinct ways
in which the leading tail can change: a logarithmic multiplier can
survive, or the inverse power itself can become different. Our aim is
to derive these changes together with their coefficients, rather than
infer a decay law from the radial falloff alone.

These two asymptotic forms occur in theories with additional fields.
Horndeski gravity couples a scalar field to the metric while retaining
second-order field equations~\cite{Horndeski:1974wa,Kobayashi:2019hr}.
Its logarithmic black-hole geometry has been used to study massless
external-field perturbations and Hawking
radiation~\cite{Yang:2024external}. The second geometry arises from a
background Kalb--Ramond antisymmetric tensor
field~\cite{Kalb:1974yc}; its nonminimal gravitational coupling and
spontaneous Lorentz-symmetry breaking yield a metric with a power-law
correction~\cite{Lessa:2020KR}. We study canonical scalar and Maxwell
fields on these fixed backgrounds. This common test-field problem
allows the effect of the asymptotic metric to be identified without
assuming that the coupled gravitational perturbations of the two
theories obey the same equations.

For the logarithmic geometry we find both terms at the leading inverse
power, $t^{-(2\ell+3)}\ln t$ and $t^{-(2\ell+3)}$, including an explicit
harmonic-number constant. For the power-law geometry with $0<p<1$, we
obtain a tail proportional to $t^{-(2\ell+p+2)}$. The scalar monopole
admits a closed leading Green function in both cases. These expressions
also show why small hair can take a very long time to become visible,
and why competing contributions can reverse the sign of a decaying
signal.

Section~\ref{sec:wave} introduces the backgrounds, wave equations, and
initial data. Section~\ref{sec:method} gives the Green-function
calculation used throughout. We then derive the logarithmic and
power-law tails in Sections~\ref{sec:log} and \ref{sec:power}, before
discussing the initial-data dependence, Schwarzschild limits, and
physical interpretation in Section~\ref{sec:discussion}.

\section{Wave Equation, Initial Data, and Zero-Frequency Solutions}
\label{sec:wave}
Both geometries allow the test-field problem to be reduced to the same
one-dimensional wave equation. We first specify the exterior region and
the initial data, then introduce the static radial solution that carries
the dependence of the tail amplitude on the source and observation radii.
This separation will let us compare the two asymptotic geometries using
one Green-function calculation~\cite{Ching:1995tj,Konoplya:2011qq}.

\subsection{The Two Backgrounds}
We use units $G=c=1$ and the areal radius $r$. Both line elements have
the form
\begin{equation}
 \dd s^2=-f(r)\dd t^2+\frac{\dd r^2}{f(r)}+r^2\dd\Omega^2.
 \label{eq:metric}
\end{equation}

The logarithmic geometry occurs in a quartic Horndeski model
\cite{Bergliaffa:2021hairy} and is described by
\begin{equation}
 f_{\log}(r)=1-\frac{2M}{r}
       +\frac{q}{r}\ln\!\left(\frac{r}{2M}\right),
 \qquad M>0,\qquad q>-2M.
 \label{eq:flog}
\end{equation}

In this range the outer event horizon is $\rh=2M$ and
$f'_{\log}(\rh)=(2M+q)/(4M^2)>0$. Indeed,
$r f_{\log}=r-2M+q\ln(r/2M)$ vanishes at $2M$ and has
positive derivative for every $r\geq2M$, so $f_{\log}>0$
outside the horizon. The degenerate case $q=-2M$ is excluded.

For the geometry with a background Kalb--Ramond
field~\cite{Lessa:2020KR}, the lapse is
\begin{equation}
 f_p(r)=1-\frac{2M}{r}+\frac{\Upsilon}{r^p},
 \qquad M>0,\qquad p>0.
 \label{eq:fp}
\end{equation}

The notation of Ref.~\cite{Lessa:2020KR} is recovered by $p=2/\lambda$.
Here $q$ has dimensions of length, while $\Upsilon$ has dimensions
of length to the power $p$. Most of our analysis concerns $0<p<1$.
For this interval either sign of $\Upsilon$ gives a unique positive,
nondegenerate horizon, below $2M$ for $\Upsilon>0$ and above it for
$\Upsilon<0$; see Appendix~\ref{app:horizons}.
For $p>1$, we assume a nondegenerate outer horizon and $f_p>0$
throughout the exterior.

Both lapse functions tend to unity, so $t$ is normalized to proper
time at spatial infinity. This limit alone does not imply the standard
finite-ADM-mass falloff~\cite{Arnowitt:1962hi}, as discussed in
Section~\ref{sec:physical}.

\subsection{Scalar and Maxwell Test fields}
We consider additional fields whose stress tensor is neglected in the
background equations. Their standard spherical decomposition gives
radial wave equations of the form used in black-hole perturbation
theory~\cite{Price:1972I,Price:1972II,Konoplya:2011qq}; the external-field
equations for the logarithmic geometry were also studied in
Ref.~\cite{Yang:2024external}. For a massless scalar satisfying
$\Box\Phi=0$, write
\begin{equation}
 \Phi(t,r,\theta,\varphi)=
 \sum_{\ell m}\frac{\Psi_{\ell m}(t,r)}rY_{\ell m}(\theta,\varphi).
 \label{eq:scalarsep}
\end{equation}

With the tortoise coordinate
\begin{equation}
 \frac{\dd x}{\dd r}=\frac1{f(r)},
 \label{eq:tortoise}
\end{equation}
the radial equation becomes
\begin{equation}
 (\partial_t^2-\partial_x^2+V_\ell^{(s)})\Psi_{\ell m}=0,\qquad
 V_\ell^{(s)}=f(r)\left[\frac{L}{r^2}+(1-s^2)\frac{f'(r)}r\right],
 \quad L=\ell(\ell+1).
 \label{eq:wave}
\end{equation}

The choice $s=0$ denotes a scalar field, with $\ell\geq0$.
For $s=1$ this is the canonical Maxwell test-field equation,
with $\ell\geq1$ and identical potentials for the two parities.
The Maxwell field is an additional minimally coupled test field,
rather than a perturbation of the matter supporting the metric.
At fixed $r$, division by $r$ in Equation~\eqref{eq:scalarsep} does not
change the scalar decay exponent.

A nondegenerate horizon corresponds to $x\to-\infty$ and an
exponentially small potential at that end.
The inverse-power tail studied here therefore comes from
$x\to+\infty$~\cite{Ching:1995tj}.

We prescribe smooth compactly supported initial data,
\begin{equation}
 \Psi(0,x)=\Psi_0(x),\qquad \partial_t\Psi(0,x)=\Pi_0(x).
 \label{eq:data}
\end{equation}

To make the normalization and initial-data dependence explicit, we use
the retarded Green-function representation
\cite{Leaver:1986gd,Andersson:1997,Konoplya:2011qq}. The Green function obeys
\begin{equation}
 (\partial_t^2-\partial_x^2+V_\ell^{(s)})G_\ell^{(s)}(t;x,y)
 =\delta(t)\delta(x-y),\qquad G_\ell^{(s)}=0\quad(t<0),
 \label{eq:green}
\end{equation}
and gives
\begin{equation}
 \Psi(t,x)=\int_{-\infty}^{\infty}
 [G(t;x,y)\Pi_0(y)+\partial_tG(t;x,y)\Psi_0(y)]\dd y.
 \label{eq:evolution}
\end{equation}

We take $t\to\infty$ with source and observation points fixed.
These are timelike-infinity tails; a limit along null infinity
requires a different calculation~\cite{Gundlach:1993tp}.

\subsection{What the Spatial Amplitude Contains}
The distant potential fixes the temporal decay, but it does not alone
fix the amplitude measured near the hole. The remaining information is
carried by a horizon-regular zero-frequency solution, as in the
Green-function analysis of Ref.~\cite{Ching:1995tj}. Let
$u_\ell^{(s)}$ solve
\begin{equation}
 \frac{\dd^2u_\ell^{(s)}}{\dd x^2}-V_\ell^{(s)}u_\ell^{(s)}=0,
 \qquad u_\ell^{(s)}\longrightarrow1\quad(x\to-\infty).
 \label{eq:static}
\end{equation}

Its growing coefficient at large radius is defined by
\begin{equation}
 u_\ell^{(s)}(r)=a_\ell^{(s)}r^{\ell+1}[1+o(1)]
             +\hbox{a subdominant solution}.
 \label{eq:staticfar}
\end{equation}

We use
\begin{equation}
 F_\ell^{(s)}=\frac{u_\ell^{(s)}}{a_\ell^{(s)}},\qquad
 \calP_\ell^{(s)}(r,r')=
 \frac{F_\ell^{(s)}(r)F_\ell^{(s)}(r')}{[(2\ell+1)!!]^2}.
 \label{eq:P}
\end{equation}

Thus $F$ has unit coefficient of $r^{\ell+1}$ at infinity.

This notation separates two questions. The time exponent and
logarithmic factors follow from the distant potential.
The amplitude at finite radii also depends on propagation through the
inner part of the exterior, which is contained in $F_\ell^{(s)}$.
For general $\ell$ we retain this exact zero-frequency function,
rather than claim an elementary closed expression.
For the scalar monopole it is known exactly:

\begin{equation}
 F_0^{(0)}(r)=r,\qquad \calP_0^{(0)}(r,r')=rr'.
 \label{eq:monostatic}
\end{equation}
Indeed, $\dd^2r/\dd x^2=ff'=V_0^{(0)}r$.

There is no growing canonical test-field mode hidden behind this
calculation. With $W=f/r$, the scalar spatial operator factorizes as
\begin{equation}
 -\partial_x^2+V_\ell^{(0)}
 =(-\partial_x-W)(\partial_x-W)+\frac{fL}{r^2}.
 \label{eq:positive}
\end{equation}

Its quadratic form is nonnegative for square-integrable perturbations
with vanishing boundary terms. The Maxwell potential is itself
nonnegative. These statements exclude negative eigenvalues associated
with exponentially growing test-field modes, even if the scalar
monopole potential has a negative part.
They do not assert stability of the coupled gravitational theory.
For the logarithmic Horndeski background, differing conclusions about
odd-parity gravitational stability have been reported in
Refs.~\cite{Zhang:2024instability,Yang:2025odd}; this separate question
is not resolved by canonical test-field decay.
The nonvanishing of $a_\ell^{(s)}$ is established in
Appendix~\ref{app:horizons}.
\section{The Asymptotic Scattering Calculation}
\label{sec:method}
We now collect the part of the Green-function analysis needed for the
two metrics. The purpose is to relate a distant term in the wave
potential to a definite power of time, while keeping track of the
cancellations caused by the centrifugal potential. We follow Ching
et al.~\cite{Ching:1994bd,Ching:1995tj} and use the retarded
normalization specified in Equation~\eqref{eq:green}.

\subsection{Why Small Frequencies Determine Late Times}
Fourier transformation changes the wave equation into an ordinary
differential equation. Let $u(\omega,x)$ be ingoing at the horizon
and $g(\omega,x)$ outgoing at infinity. With
$\mathcal W=g\,\partial_xu-u\,\partial_xg$, its Green function is
\begin{equation}
 \widetilde G(\omega;x,y)=
 \frac{u(\omega,x_<)g(\omega,x_>)}{\mathcal W(\omega)},
 \qquad x_<=\min(x,y),\quad x_>=\max(x,y).
 \label{eq:frequencygreen}
\end{equation}

The inverse transform contains poles giving the exponentially damped
ringing, and a discontinuity extending down the negative imaginary
frequency axis~\cite{Leaver:1986gd,Andersson:1997}. Define
$\Delta\widetilde G(-i\sigma)=
\widetilde G(-i\sigma+0)-\widetilde G(-i\sigma-0)$.
Its contribution~is
\begin{equation}
 G_{\mathrm{tail}}(t;x,y)=
 -\frac{i}{2\pi}\int_0^\infty
 e^{-\sigma t}\Delta\widetilde G(-i\sigma;x,y)\dd\sigma.
 \label{eq:cutintegral}
\end{equation}

As $t$ increases, this integral samples progressively smaller
$\sigma$. Thus the late tail is found from the small-frequency
discontinuity, without finding the quasinormal poles.

\subsection{A Power-Law Potential and Its Time Dependence}
It is useful to begin with a single inverse power, because logarithms
can subsequently be obtained by differentiation with respect to its
exponent~\cite{Ching:1994bd,Ching:1995tj}. Suppose that the potential has
the asymptotic form
\begin{equation}
 V_\ell(x)=\frac L{x^2}+\frac A{x^a}+o(x^{-a}),\qquad a>2.
 \label{eq:genericV}
\end{equation}

The centrifugal term is part of the reference problem, not a small
perturbation. In the method of
Refs.~\cite{Ching:1994bd,Ching:1995tj}, the other term produces a
low-frequency discontinuity proportional to
$\sigma^{2\ell+a-1}$, where $\omega=-i\sigma$, $\sigma>0$.
Its inverse transform uses
\begin{equation}
 \int_0^\infty e^{-\sigma t}\sigma^{2\ell+a-1}\dd\sigma
 =\Gamma(2\ell+a)t^{-(2\ell+a)}.
 \label{eq:laplace}
\end{equation}

The multipole-dependent factor is
\begin{equation}
 C_\ell(a)=\prod_{j=0}^{\ell-1}\frac{a-2j-3}{a+2j+1},
 \qquad C_0(a)=1,
 \label{eq:C}
\end{equation}
and we define
\begin{equation}
 \calB_\ell(a)=2^{a-1}
 \frac{\Gamma(2\ell+a)}{\Gamma(a)}C_\ell(a).
 \label{eq:B}
\end{equation}

More explicitly, the leading discontinuity is
\begin{equation}
 \Delta\widetilde G(-i\sigma;r,r')
 \sim-2\pi i A\calP_\ell(r,r')
 \frac{2^{a-1}C_\ell(a)}{\Gamma(a)}
 \sigma^{2\ell+a-1}.
 \label{eq:discontinuity}
\end{equation}

Equations~\eqref{eq:cutintegral} and \eqref{eq:laplace}
now give the time dependence and its normalization.
With Equation~\eqref{eq:green} as our convention,
\begin{equation}
 G_\ell(t;r,r')=
 -A\calP_\ell(r,r')\calB_\ell(a)t^{-(2\ell+a)}
 +o(t^{-(2\ell+a)}),
 \label{eq:master}
\end{equation}
when the displayed coefficient is nonzero.
Appendix~\ref{app:normalization} gives an independent monopole
normalization check.

This first far-region scattering term does not require a weak
potential near the hole. For $a>2$, the dimensionless strength at
distance $x$ behaves as $|A|x^{2-a}$ and tends to zero as the
scattering point moves outward.
The exact factor $\calP_\ell$ retains the inner propagation.
This is a late-time expansion, rather than a small-hair approximation.

The exceptional cases identified in
Refs.~\cite{Ching:1994bd,Ching:1995tj} are explicit in
Equation~\eqref{eq:C}, which shows why reading off $a$ alone can fail.
It vanishes at odd integers $a<2\ell+3$. In particular,
\begin{equation}
 \calB_\ell(3)=0\quad(\ell\geq1),\qquad \calB_0(3)=4.
 \label{eq:cancel}
\end{equation}

One must then examine logarithms, further inverse powers, or higher
scattering orders.

\subsection{Generating Logarithms}
The power-law result also supplies the logarithmic terms needed for
the first metric. Following the exponent-differentiation argument of
Refs.~\cite{Ching:1994bd,Ching:1995tj}, choose a reference length $R$
and use the identity
\begin{equation}
 \left.(-\partial_a)^m\frac{R^{a-3}}{x^a}\right|_{a=3}
 =\frac{\ln^m(x/R)}{x^3}
 \label{eq:logderivative}
\end{equation}
allows one to generate logarithmic potentials from a power law.
Apply the same derivatives to the time-dependent part of
Equation~\eqref{eq:master}. They act on the asymptotic scattering expression;
the zero-frequency factor for the actual background is kept fixed.

For example, let the potential terms of interest be
\begin{equation}
 V_\ell(x)=\frac L{x^2}
 +\frac{a_2\ln^2(x/R)+a_1\ln(x/R)+a_0}{x^3}
 +o(x^{-3}).
 \label{eq:polyV}
\end{equation}

In our examples the remainder has extra inverse powers with logarithms
and produces a smaller time contribution.
Writing $T=\ln(t/R)$ gives
\begin{align}
 G_\ell={}&-\calP_\ell t^{-(2\ell+3)}
 \left\{a_2[\calB_\ell''-2T\calB_\ell'+T^2\calB_\ell]
 +a_1[-\calB_\ell'+T\calB_\ell]+a_0\calB_\ell\right\}_{a=3}
 +o(t^{-(2\ell+3)}).
 \label{eq:polyG}
\end{align}

For $\ell\geq1$, Equation~\eqref{eq:cancel} removes $T^2$ but
leaves a term proportional to $T$.
A squared spatial logarithm therefore gives a single leading
temporal logarithm. This is the central difference from Schwarzschild.
\section{Logarithmic Hair}
\label{sec:log}
The logarithmic correction in Equation~\eqref{eq:flog} changes both the
local wave potential and the travel time to a distant scattering point.
Both effects contribute to the same leading late-time order and must
be combined before applying the result of Section~\ref{sec:method}.
We therefore first express the potential in the tortoise coordinate,
then evaluate the resulting logarithmic Green-function terms. This
order makes the centrifugal cancellation of
Refs.~\cite{Ching:1994bd,Ching:1995tj} explicit.

\subsection{The Tortoise Coordinate at Large Radius}
We need only the first correction to the relation between areal radius
and tortoise coordinate. Although this correction is small compared
with $r$, its logarithms contribute directly to the tail coefficient.
Set $R=2M$ and $z=\ln(r/R)$. At large $r$,
\begin{equation}
 \frac1{f_{\log}}=1+\frac{2M-qz}{r}
 +O\!\left(\frac{M^2+q^2z^2}{r^2}\right).
 \label{eq:logreciprocal}
\end{equation}

Choose the additive constant in $x$ so that
\begin{equation}
 x=r+2Mz-\frac q2z^2
 +O\!\left(\frac{M^2+q^2z^2}{r}\right).
 \label{eq:logx}
\end{equation}

Inverting to the required order gives
\begin{equation}
 r=x-2M\ln(x/R)+\frac q2\ln^2(x/R)
 +O\!\left(\frac{\ln^3(x/R)}x\right),
 \label{eq:logr}
\end{equation}
with fixed dimensional parameters understood in the last order symbol.

The reason for doing this first is simple.
Even the centrifugal term $L/r^2$ acquires a squared logarithm
when expressed in $x$.
The hair changes the travel time to a distant scattering point,
and this change contributes at the same inverse-power order as
the explicit curvature term.

\subsection{The Asymptotic Potential}
With the coordinate relation in hand, we can compare the different
parts of the potential at the same radius $x$. Substituting
Equation~\eqref{eq:logr} into Equation~\eqref{eq:wave} gives
\begin{equation}
 V_\ell^{(s)}(x)=\frac L{x^2}
 +\frac{a_2\ln^2(x/R)+a_1\ln(x/R)+a_0}{x^3}
 +O\!\left(\frac{\ln^4(x/R)}{x^4}\right),
 \label{eq:logV}
\end{equation}
where
\begin{align}
 a_2&=-qL,\nonumber\\
 a_1&=4ML+qL-(1-s^2)q,\nonumber\\
 a_0&=-2ML+(1-s^2)(2M+q).
 \label{eq:logcoeff}
\end{align}

Changing the additive constant in $x$ changes $a_0$ for $\ell\geq1$.
It cannot change the tail at the displayed time order, because
$a_0$ multiplies $\calB_\ell(3)=0$.

For a scalar monopole the centrifugal terms vanish:
\begin{equation}
 V_0^{(0)}(x)=
 \frac{2M+q-q\ln(x/R)}{x^3}
 +O\!\left(\frac{\ln^3(x/R)}{x^4}\right).
 \label{eq:logVmono}
\end{equation}

It has only one spatial logarithm, but $\calB_0(3)\neq0$.
It therefore also gives a single temporal logarithm.
The monopole and higher multipoles reach the same temporal
logarithmic degree through different intermediate cancellations.

\subsection{The Complete Time Coefficient at the Leading Inverse Power}
The potential now has precisely the logarithmic form considered in
Equation~\eqref{eq:polyG}. To retain the constant term together with the
leading logarithm, we need the first two derivatives of the scattering
coefficient at its exceptional zero.
Let $H_n=\sum_{k=1}^n k^{-1}$ and $H_0=0$.
For $\ell\geq1$ the needed derivatives are
\begin{align}
 \calB_\ell'(3)&=(-1)^{\ell-1}\frac{(2\ell+2)!}{L},
 \label{eq:Bprime}\\
 \frac{\calB_\ell''(3)}{\calB_\ell'(3)}
 &=2\ln2+2H_{2\ell+2}-2-H_{\ell-1}-H_{\ell+1}.
 \label{eq:Bsecond}
\end{align}

Their elementary derivation is given in Appendix~\ref{app:constants}.
Define
\begin{equation}
 k_\ell^{(s)}=\ln2+H_{2\ell+2}-H_\ell-\frac12+\frac{s^2}{2L},
 \quad \ell\geq1,\qquad k_0^{(0)}=1+\ln2.
 \label{eq:k}
\end{equation}

The Green function is then
\begin{equation}
  G_\ell^{(s)}(t;r,r')=
 4(-1)^{\ell+1}(2\ell+2)!\calP_\ell^{(s)}(r,r')
 \frac{M-\dfrac q2[\ln(t/2M)-k_\ell^{(s)}]}{t^{2\ell+3}}
 +o(t^{-(2\ell+3)}).
 \label{eq:logGfinal}
\end{equation}

This retains both the logarithmic and constant terms at the same
inverse power of time. It is an expansion in late time, with $M,q$
fixed, rather than an expansion to first order in $q$.
In particular, $\calP_\ell^{(s)}$ includes the full dependence of
zero-frequency propagation on $q$.

For $\ell=0$, the spatial factor is explicit:
\begin{equation}
 G_0^{(0)}(t;r,r')=\frac{4rr'}{t^3}
 \left[q\ln\!\left(\frac{t}{4M}\right)-q-2M\right]+o(t^{-3}).
 \label{eq:logmono}
\end{equation}

This is a closed leading-order Green function at arbitrary fixed
exterior radii. Several low-multipole constants are given in
Table~\ref{tab:k}.
The scalar and Maxwell fields have the same leading logarithmic
structure; their constants and spatial factors retain the field
dependence.

\vspace{-12pt}
\begin{table}[H]
\centering
\caption{Constants in Equation~\eqref{eq:logGfinal}. The common $\ln2$
is separated so that all remaining entries are exact rational~numbers.}
\label{tab:k}
\newcolumntype{C}{>{\centering\arraybackslash}X} 
\begin{tabularx}{\textwidth}{CCC}
\toprule
\boldmath{$\ell$} & \boldmath{$k_\ell^{(0)}-\ln2$} & \boldmath{$k_\ell^{(1)}-\ln2$}\\
\midrule
$0$ & $1$ & ---\\
$1$ & $7/12$ & $5/6$\\
$2$ & $9/20$ & $8/15$\\
$3$ & $323/840$ & $179/420$\\
\bottomrule
\end{tabularx}
\end{table}

\subsection{From the Green Function to a Signal}
The Green function describes the response to a localized impulse.
A specified initial perturbation follows by the convolution in
Equation~\eqref{eq:evolution}; this step also identifies which data excite
the displayed tail~\cite{Gundlach:1993tp,Ching:1995tj}.
For initial velocity with a nonzero projection
\begin{equation}
 \calI_\ell^{(s)}=\int_{-\infty}^{\infty}
 F_\ell^{(s)}(r(y))\Pi_0(y)\dd y\neq0,
 \label{eq:moment}
\end{equation}
the resulting signal is
\begin{equation}
 \Psi_\ell^{(s)}(t,r)=
 \frac{4(-1)^{\ell+1}(2\ell+2)!}{[(2\ell+1)!!]^2}
 F_\ell^{(s)}(r)\calI_\ell^{(s)}
 \frac{M-\dfrac q2[\ln(t/2M)-k_\ell^{(s)}]}{t^{2\ell+3}}
 +o(t^{-(2\ell+3)}).
 \label{eq:logsignal}
\end{equation}

The contribution from $\Psi_0$ in Equation~\eqref{eq:evolution} is
one inverse power smaller. For $q\neq0$ and generic data,
\begin{equation}
 \Psi_\ell^{(s)}\sim t^{-(2\ell+3)}\ln t.
 \label{eq:loglaw}
\end{equation}

At $q=0$ the logarithm disappears and the Price law
returns~\cite{Price:1972I,Price:1972II}.
The stated leading tail need not be present when the initial-data
projection vanishes.

\subsection{Why Small Positive Hair Can Reverse the Sign}
The two terms in the numerator of Equation~\eqref{eq:logGfinal}
have a useful physical interpretation.
The term proportional to $M$ gives the ordinary curvature-scattering
contribution. The term proportional to $q$ grows relative to it as
$\ln t$. A small hair parameter therefore need not give a uniformly
small relative correction to the final tail.

For $q<0$ the leading logarithmic contribution ultimately has the
same sign as the mass contribution. For $q>0$ it has the opposite
sign. The displayed asymptotic coefficient then vanishes at
\begin{equation}
 t_{\mathrm{zero},\ell}^{(s)}
 =2M\exp\!\left(\frac{2M}{q}+k_\ell^{(s)}\right).
 \label{eq:logzero}
\end{equation}

For $q/M\ll1$ this is very large, so the predicted zero lies in the
late-time region of applicability.
Equation~\eqref{eq:logzero} is the zero of the two retained time
terms. Smaller contributions shift the zero of a particular waveform
and must be retained in its immediate neighborhood.
A sign change of a decaying field is not an instability.

For a scalar monopole the same timescale can be read directly from
the geometry. The lapse derivative changes sign at
\begin{equation}
 r_{\mathrm{turn}}=2M\exp\!\left(1+\frac{2M}{q}\right).
 \label{eq:rturn}
\end{equation}

The potential $ff'/r$ changes sign there, and
Equation~\eqref{eq:logzero} gives
$t_{\mathrm{zero},0}^{(0)}=2r_{\mathrm{turn}}$
at the displayed asymptotic order.
A wave scattered at a distant radius returns after approximately
twice that radius. Thus the analytical coefficient agrees with the
elementary backscattering picture.

This also explains a difficulty in fitting finite-time exponents.
Away from a zero, define $\nue=-\dd\ln|\Psi|/\dd\ln t$.
To the retained order,
\begin{equation}
 \nue=2\ell+3+
 \frac{q}{2M-q[\ln(t/2M)-k_\ell^{(s)}]}.
 \label{eq:logindex}
\end{equation}

Ultimately $\nue$ approaches $2\ell+3$ from below, with a
correction of order $1/\ln t$.
A slowly drifting exponent approaching the Schwarzschild value
therefore does not establish the absence of a leading logarithmic
multiplier.
\section{Power-Law Hair}
\label{sec:power}
The power-law correction in Equation~\eqref{eq:fp} provides a second way
to alter distant scattering. When $0<p<1$, it decreases more slowly
than the mass term and changes the first inverse power beyond the
centrifugal potential. The calculation follows the same steps as in
the logarithmic case, but the relevant exponent lies outside the
exceptional cases of Refs.~\cite{Ching:1994bd,Ching:1995tj}.

\subsection{A Slower Metric Term Changes the Leading Scattering Power}
Take Equation~\eqref{eq:fp} with $0<p<1$, $\Upsilon\neq0$.
Its first tortoise-coordinate correction is
\begin{equation}
 x=r-\frac{\Upsilon}{1-p}r^{1-p}+o(r^{1-p}),\qquad
 r=x+\frac{\Upsilon}{1-p}x^{1-p}+o(x^{1-p}).
 \label{eq:px}
\end{equation}

The mass term and further powers of $\Upsilon$ are smaller than
the displayed correction as $r\to\infty$.
For some $p$, those further powers give additional growing terms
in $x(r)$, but do not change its first correction.

Expanding both parts of the potential gives
\begin{align}
 \frac{f_pL}{r^2}
 &=\frac L{x^2}-\frac{\Upsilon L(1+p)}{1-p}x^{-(p+2)}
   +o(x^{-(p+2)}), \label{eq:pcentrifugal}\\
 \frac{f_pf_p'}r
 &=-p\Upsilon x^{-(p+2)}+o(x^{-(p+2)}).
 \label{eq:pcurvature}
\end{align}
Hence
\begin{align}
 V_\ell^{(s)}(x)
 &=\frac L{x^2}-\Upsilon\calE_\ell^{(s)}(p)x^{-(p+2)}
       +o(x^{-(p+2)}), \label{eq:pV}\\
 \calE_\ell^{(s)}(p)
 &=(1-s^2)p+\frac{1+p}{1-p}L.
 \label{eq:E}
\end{align}

For all allowed field multipoles, $\calE_\ell^{(s)}(p)>0$.
Because $2<p+2<3$, $C_\ell(p+2)$ has no zero in this interval.
There is therefore no exceptional cancellation of the kind discussed
in Refs.~\cite{Ching:1994bd,Ching:1995tj}.

Equation~\eqref{eq:master} now gives
\begin{equation}
 G_\ell^{(s)}(t;r,r')=
 \Upsilon\calE_\ell^{(s)}(p)\calB_\ell(p+2)
 \calP_\ell^{(s)}(r,r')t^{-(2\ell+p+2)}
 +o(t^{-(2\ell+p+2)}).
 \label{eq:pG}
\end{equation}

For a nonzero projection \eqref{eq:moment}, the signal is
\begin{equation}
 \Psi_\ell^{(s)}(t,r)=
 \frac{\Upsilon\calE_\ell^{(s)}(p)\calB_\ell(p+2)}
 {[(2\ell+1)!!]^2}
 F_\ell^{(s)}(r)\calI_\ell^{(s)}t^{-(2\ell+p+2)}
 +o(t^{-(2\ell+p+2)}),
 \label{eq:psignal}
\end{equation}
so that
\begin{equation}
 \Psi_\ell^{(s)}\sim t^{-(2\ell+p+2)},\qquad0<p<1.
 \label{eq:plaw}
\end{equation}

Its exponent is smaller than the Schwarzschild exponent by $1-p$.
The cause is a term which decreases more slowly at large radius,
rather than a large modification close to the horizon.

For the scalar monopole, $\calE_0^{(0)}=p$ and
$\calB_0(p+2)=2^{p+1}$, giving the completely explicit result
\begin{equation}
 G_0^{(0)}(t;r,r')=2^{p+1}p\Upsilon rr't^{-(p+2)}
 +o(t^{-(p+2)}).
 \label{eq:pmono}
\end{equation}

Table~\ref{tab:p} illustrates the exponent with simple exact values.

\begin{table}[H]
\centering
\caption{Decay exponent $n$ in $\Psi_\ell\sim t^{-n}$
for generic compact data. These are analytical values, not fitted
numerical exponents. The scalar allows all columns; Maxwell starts
at $\ell=1$.}
\label{tab:p}
\newcolumntype{C}{>{\centering\arraybackslash}X} 
\begin{tabularx}{\textwidth}{CCCC}
\toprule
\boldmath{$p$} & \boldmath{$\ell=0$} & \boldmath{$\ell=1$} & \boldmath{$\ell=2$}\\
\midrule
$1/3$ & $7/3$ & $13/3$ & $19/3$\\
$1/2$ & $5/2$ & $9/2$ & $13/2$\\
$2/3$ & $8/3$ & $14/3$ & $20/3$\\
Schwarzschild & $3$ & $5$ & $7$\\
\bottomrule
\end{tabularx}
\end{table}

\subsection{At and Above \texorpdfstring{$p=1$}{p=1}}
The endpoint $p=1$ must be treated in the metric before expanding
the tortoise coordinate:
\begin{equation}
 f_1(r)=1-\frac{2M_{\mathrm{eff}}}{r},\qquad
 M_{\mathrm{eff}}=M-\frac{\Upsilon}{2}.
 \label{eq:pone}
\end{equation}

For $M_{\mathrm{eff}}>0$ this is precisely Schwarzschild with a
different mass, and the tail is
$t^{-(2\ell+3)}$~\cite{Price:1972I,Price:1972II}.
The factors $1/(1-p)$ in the intermediate expansion are not
physical singularities of the metric at $p=1$.

For $p>1$, $M>0$, the mass term is the slowest decreasing metric
correction. With an irrelevant coordinate constant fixed, the leading
potential is
\begin{equation}
 V_\ell^{(s)}(x)=\frac L{x^2}
 +\frac{4ML\ln(x/R)+2M(1-s^2-L)}{x^3}
 +o(x^{-3}).
 \label{eq:pfastV}
\end{equation}

The logarithm gives the Price tail for $\ell\geq1$; the scalar
monopole follows from its $2M/x^3$ term.
In our normalization,
\begin{equation}
 G_\ell^{(s)}(t;r,r')=
 4M(-1)^{\ell+1}(2\ell+2)!\calP_\ell^{(s)}(r,r')
 t^{-(2\ell+3)}+o(t^{-(2\ell+3)}).
 \label{eq:pfastG}
\end{equation}

The exponent is unchanged, although the spatial amplitude can still
depend on $\Upsilon$.
We do not extend this statement to a zero mass term or an extremal
horizon.

\subsection{A Small Hair Parameter and a Late Crossover}
For fixed $0<p<1$, the new contribution vanishes as $\Upsilon\to0$,
but decreases more slowly in time than the mass contribution.
It can therefore dominate after a sufficiently long wait.
To estimate that wait for weak hair, retain the terms linear in
$\Upsilon$ alongside the Schwarzschild term.
Their magnitudes become comparable at
\begin{equation}
 t_\times\simeq
 \left[\frac{4M(2\ell+2)!}
 {|\Upsilon|\calE_\ell^{(s)}(p)|\calB_\ell(p+2)|}\right]^{1/(1-p)}.
 \label{eq:pcross}
\end{equation}

This is a weak-hair estimate for fixed $p$, not a uniform expansion
at either endpoint.
Terms nonlinear in $\Upsilon$, including coincident inverse powers
for some rational $p$, have not been included in this estimate.
They do not change the leading law \eqref{eq:plaw}.

The crossover grows as a power of $1/|\Upsilon|$, in contrast with
the exponentially large logarithmic timescale in Equation~\eqref{eq:logzero}.
In both examples a small metric deformation can be hard to recognize
during finite-time observations, although its eventual tail is distinct.

For $0<p<1$, $C_\ell(p+2)$ has sign $(-1)^\ell$.
A positive $\Upsilon$ therefore gives a leading hair contribution
of opposite sign to the mass contribution for the same initial-data
projection. Their competition can again produce a late sign reversal
in the weak-hair regime.
For negative $\Upsilon$ their signs agree.
The exponent itself is independent of that sign.
\section{Interpretation and Scope}
\label{sec:discussion}
The two calculations identify changes in the final decay, but their
interpretation requires some care. The measured signal depends on the
initial data, and the asymptotic law assumes that the stated metric
continues to arbitrarily large radius. We discuss these points before
comparing the result with broader statements about tail~universality.

\subsection{Initial Data and Measured Exponents}
The preceding laws assume a nonzero initial-velocity projection
$\calI_\ell^{(s)}$.
For momentarily stationary compact data, $\Pi_0=0$, the signal
comes instead from the time derivative of the Green function, as is
explicit in the initial-value representation
\cite{Ching:1995tj,Konoplya:2011qq,Casals:2015tail}.
If $\calJ_\ell^{(s)}=\int F_\ell^{(s)}(r(y))\Psi_0(y)\dd y$
is nonzero, the leading power is one order faster.
Table~\ref{tab:summary} collects these possibilities.
\vspace{-12pt}

\begin{table}[H]
\centering
\caption{Leading fixed-radius field behavior. The generic column
assumes nonzero initial-velocity projection. The stationary column
assumes compact data with $\Pi_0=0$ and nonzero displacement projection.
Horizons are nondegenerate. The first two rows require nonzero hair.}
\label{tab:summary}
\newcolumntype{C}{>{\centering\arraybackslash}X} 
\begin{tabularx}{\textwidth}{CCC}
\toprule
\textbf{Metric Correction} & \textbf{Generic Compact Data} & \textbf{Stationary Compact Data}\\
\midrule
$q\ln(r/2M)/r$ &
$t^{-(2\ell+3)}\ln t$ & $t^{-(2\ell+4)}\ln t$\\
$\Upsilon/r^p$, $0<p<1$ &
$t^{-(2\ell+p+2)}$ & $t^{-(2\ell+p+3)}$\\
$\Upsilon/r^p$, $p>1$, $M>0$ &
$t^{-(2\ell+3)}$ & $t^{-(2\ell+4)}$\\
\bottomrule
\end{tabularx}
\end{table}

Compact support matters here.
An initially static multipole extending to infinity is a different
initial-value problem from momentarily stationary compact data.
Its pre-existing asymptotic field can change the decay law
\cite{Price:1972I,Gundlach:1993tp}.
A vanishing projection, an extremal horizon, a massive field, or
observation at null infinity also requires further analysis.
In particular, oscillatory massive tails do not follow by inserting
a field mass into our formulas. Massive fields have a different
low-frequency structure and can develop an oscillatory asymptotic
tail~\cite{Koyama:2001qw,Konoplya:2011qq}.

The small-hair limits have a precise interpretation.
For logarithmic hair, the leading logarithmic amplitude vanishes as
$q\to0$, but its ratio to the mass contribution grows as $\ln t$
at every fixed nonzero $q$.
For power-law hair even the exponent depends on the order of limits:
\begin{equation}
 \lim_{\Upsilon\to0,\,\Upsilon\neq0}\lim_{t\to\infty}\nue
 =2\ell+p+2,\qquad
 \lim_{t\to\infty}\lim_{\Upsilon\to0}\nue=2\ell+3,
 \quad0<p<1.
 \label{eq:limits}
\end{equation}

There is no discontinuity of the finite-time solution.
The time at which the hair dominates moves outward without bound
as the hair is removed.

\subsection{Asymptotic Mass and Physical Interpretation}
\label{sec:physical}
The slow falloff responsible for the modified tails also affects the
interpretation of the metric parameters. In spherical symmetry this
is conveniently seen from the geometrical mass
function~\cite{Misner:1964je}, defined here by $f=1-2m(r)/r$:
\begin{equation}
 m_{\log}(r)=M-\frac q2\ln(r/2M),\qquad
 m_p(r)=M-\frac{\Upsilon}{2}r^{1-p}.
 \label{eq:massfunctions}
\end{equation}

For nonzero $q$, or nonzero $\Upsilon$ with $0<p<1$, these
functions do not approach a finite constant.
Thus $M$ is an integration parameter, not a finite standard ADM
mass~\cite{Arnowitt:1962hi}.
For $p>1$, by contrast, $m_p(r)\to M$.

An effective Einstein source can be assigned to the specified metric.
This is a geometrical diagnostic, not a replacement for the stress
tensor or stability conditions of its original modified theory:
\begin{equation}
 \rho_{\mathrm{eff}}=\frac{m'}{4\pi r^2},\qquad
 p_{r,\mathrm{eff}}=-\rho_{\mathrm{eff}},\qquad
 p_{t,\mathrm{eff}}=-\frac{m''}{8\pi r}.
 \label{eq:effective}
\end{equation}
Consequently,
\begin{align}
 \rho_{\log,\mathrm{eff}}&=-\frac q{8\pi r^3},
 &p_{t,\log,\mathrm{eff}}&=\frac12\rho_{\log,\mathrm{eff}},
 \label{eq:rholog}\\
 \rho_{p,\mathrm{eff}}&=\frac{(p-1)\Upsilon}{8\pi r^{p+2}},
 &p_{t,p,\mathrm{eff}}&=\frac p2\rho_{p,\mathrm{eff}}.
 \label{eq:rhop}
\end{align}

Positive $q$, or positive $\Upsilon$ with $p<1$, therefore gives
negative effective Einstein density; the opposite signs give positive
density.
These facts place the slow falloff in context.
They do not establish a healthy perturbation spectrum in either
modified gravitational theory.

Extension to arbitrarily large radius is part of the problem
definition.
If a slowly decaying matter distribution is terminated and matched to
Schwarzschild at a finite radius, its scattering can govern an
intermediate tail. At sufficiently late times, the final
Schwarzschild exterior restores the corresponding Price
law~\cite{Ching:1995tj,Rosato:2025tails}.
The limits of late time and of an infinitely extended environment
therefore need not agree.

Recent work emphasizes tail universality for broad classes of
black-hole potentials and matter distributions
\cite{Rosato:2025tails}.
The relevant distinction here is the asymptotic falloff.
A term $\ln r/r$ or $r^{-p}$ with $p<1$ does not preserve a finite
Schwarzschild mass coefficient at infinity.
In the tortoise coordinate it produces the squared logarithm or the
power between $x^{-2}$ and $x^{-3}$ derived above.
The existence of a centrifugal term alone is consequently
insufficient to infer a Schwarzschild tail.

For clarity, the untruncated Navarro--Frenk--White lapse discussed in
Ref.~\cite{Rosato:2025tails} has the expansion
\begin{equation}
 f_{\mathrm{NFW}}(r)=
 (1+r/r_s)^{-A/r}-\frac{2M}{r}
 =1-\frac{2M+A\ln(r/r_s)}r
 +O\!\left(\frac{\ln^2(r/r_s)}{r^2}\right),
 \qquad A>0.
 \label{eq:NFWcomparison}
\end{equation}

For canonical test fields this belongs to the same leading logarithmic
class, with $q=-A$ after a change of reference scale and mass constant.
Our calculation therefore predicts a logarithmic multiplier for that
untruncated asymptotic form as well.
The limiting power index is nevertheless $2\ell+3$.
Agreement of that index with Schwarzschild does not distinguish a
pure Price tail from a logarithmically multiplied one.
This distinction, together with whether the halo is cut off, must be
kept explicit when comparing asymptotic claims.

\subsection{A Broader Consequence of the Logarithmic Calculation}
The mechanism can be stated independently of a particular action.
Suppose the highest logarithmic term in a metric is
\begin{equation}
 f(r)=1+\frac{a_m}{r}\ln^m(r/R)
 +\frac{\hbox{lower logarithmic powers}}r
 +\hbox{faster decreasing terms},\qquad m\geq1,
 \label{eq:generalmetric}
\end{equation}
where $m$ is an integer and $a_m\neq0$ is fixed.
For $\ell\geq1$, the tortoise transformation gives
$-2a_mL\ln^{m+1}(x/R)/[(m+1)x^3]$ in the potential.
The simple zero of $\calB_\ell$ at $a=3$ lowers the logarithmic
degree by one in time.
For the scalar monopole, the curvature term already has degree $m$
and there is no such cancellation.
Both routes give
\begin{equation}
 G_\ell^{(s)}
 \sim2a_m(-1)^\ell(2\ell+2)!\calP_\ell^{(s)}
 t^{-(2\ell+3)}\ln^m(t/R).
 \label{eq:generallog}
\end{equation}

Equation~\eqref{eq:logGfinal} is the $m=1$ example with its next
logarithmic degree, namely the constant term, also evaluated.

\section{Conclusions}
We have applied the asymptotic Green-function method of Ching
et al.~\cite{Ching:1994bd,Ching:1995tj}
to canonical massless scalar and Maxwell test fields on two specified
black-hole geometries.
The decisive step is to express the potential in the tortoise
coordinate before identifying its distant scattering terms.

For logarithmic hair, the tortoise coordinate contains $\ln^2 r$.
The squared logarithm in the higher-multipole potential combines with
the exceptional cancellation at inverse power three to give
$t^{-(2\ell+3)}\ln t$.
The scalar monopole has a different intermediate potential but the
same temporal logarithmic degree.
We obtained both the logarithmic and constant coefficients at this
inverse power, including the harmonic-number constant
\eqref{eq:k}.
The monopole Green function is explicit; higher multipoles retain an
exactly defined zero-frequency spatial factor.
For positive logarithmic hair, the two retained terms predict a
late sign reversal whose timescale is exponentially large at small hair.

For power-law hair with $0<p<1$, the first noncentrifugal term
decreases as $x^{-(p+2)}$, and the tail is
$t^{-(2\ell+p+2)}$.
There is no exceptional cancellation in this interval.
Its coefficient is given in Equation~\eqref{eq:pG}, with a closed
monopole result in Equation~\eqref{eq:pmono}.
The Price exponent returns for $p>1$, $M>0$, while $p=1$
simply changes the Schwarzschild mass.

These differences arise from slow asymptotic falloff.
They do not imply that an arbitrary near-horizon deformation changes
the Price law.
The derivation needs neither numerical wave evolution nor a
quasinormal spectrum. It concerns fixed-background test fields and
leaves the gravitational stability of the proposed supporting
theories as a separate question.

		\section*{Funding}
This research received no external funding.

		\section*{Data Availability Statement}
        Not applicable.

		\section*{Conflicts of Interest}
The authors declare no conflict of interest.

	\section*{Use of AI and AI-Assisted Technologies}
During the preparation of this work, the author used ChatGPT to assist in preparing the LaTeX manuscript and verifying the results. After using this service, the author reviewed and edited the content as needed and takes full responsibility for the content of the published article.

\appendix
\renewcommand{\thesection}{\Alph{section}}
\titleformat{\section}{\raggedright \fontsize{10}{10}\selectfont\bfseries}{Appendix \thesection. \space}{0pt}{}\renewcommand{\thetable}{A\arabic{table}}
\setcounter{equation}{0}
\renewcommand{\theequation}{A\arabic{equation}}

\section{The Exterior and Zero-Frequency Normalization}
\label{app:horizons}
The main calculation assumes a regular exterior and a nonzero growing
coefficient for the horizon-regular static solution. We verify these
properties here and give the centrifugal normalization used in
Equation~\eqref{eq:P}.

For $0<p<1$, let $N(r)=rf_p(r)=r-2M+\Upsilon r^{1-p}$.
If $\Upsilon>0$, $N'>0$, $N(0)=-2M$, and $N\to+\infty$,
so there is one root below $2M$.
For $\Upsilon<0$, $N'$ increases from $-\infty$ to $1$:
$N$ first decreases from a negative value, has one minimum, and
then increases through zero once.
The root lies above $2M$.
At either root,
\begin{equation}
 \rh f_p'(\rh)=1+(1-p)\Upsilon\rh^{-p}>0.
 \label{eq:phorizon}
\end{equation}
For negative $\Upsilon$, the horizon equation implies
$\Upsilon\rh^{-p}>-1$, so this expression exceeds $p$.

For the scalar static solution, set $u=r\phi$. Then
\begin{equation}
 \frac{\dd}{\dd r}\left(r^2f\frac{\dd\phi}{\dd r}\right)-L\phi=0.
 \label{eq:scalarstatic}
\end{equation}
For $\ell>0$, a positive horizon-regular solution has
$\phi'(\rh)=L\phi(\rh)/[\rh^2f'(\rh)]>0$.
Integration shows that it stays positive and increasing, so it cannot
become the decaying static solution at infinity.
For $\ell=0$, regularity gives constant $\phi$, hence $u\propto r$.
For Maxwell, $u''=V_\ell^{(1)}u$ and $V_\ell^{(1)}>0$;
a positive horizon-regular solution also stays positive and increasing.
Thus the growing coefficient in Equation~\eqref{eq:P} is nonzero.

The small-frequency outgoing centrifugal solution has leading
behavior proportional to $(2\ell-1)!!(i\omega x)^{-\ell}$.
Its Wronskian with $u\sim a_\ell x^{\ell+1}$ contains
$(2\ell+1)!!a_\ell$, up to a sign or phase which disappears
in the product of Wronskians.
This gives $[(2\ell+1)!!]^2$ in Equation~\eqref{eq:P}.

\section{A Monopole Normalization Check}
\label{app:normalization}
The monopole allows a direct check of the overall scattering
coefficient without the multipole algebra. We use the first distant
scattering contribution on a flat half-line, then restore the
zero-frequency propagation factors of the black-hole problem.

For the flat half-line reference problem with a regular origin,
\begin{equation}
 G_{\mathrm{flat}}(t;x,y)=\frac12
 [\Theta(t-|x-y|)-\Theta(t-x-y)].
 \label{eq:flatgreen}
\end{equation}
Insert a weak distant potential $U(z)$ once.
The convolution of the two rectangular pulses, integrated over the
scattering radius and intermediate time, has weight $xy/2$.
Since $z=t/2+O(x+y)$,
\begin{equation}
 G_{\mathrm{tail}}(t;x,y)\sim-\frac{xy}{2}U(t/2).
 \label{eq:monocheck}
\end{equation}
For $U=A/x^a$ this is $-2^{a-1}Axy\,t^{-a}$,
which agrees with Equation~\eqref{eq:master}.
For a black-hole exterior, zero-frequency propagation replaces the
flat factors by $F_0(r)=r$.
Using $U=[2M+q-q\ln(x/2M)]/x^3$ reproduces
Equation~\eqref{eq:logmono}, including its constant.
Using $U=-p\Upsilon x^{-(p+2)}$ gives Equation~\eqref{eq:pmono}.

\section{Evaluation of the Logarithmic Constants}
\label{app:constants}
The constants in Section~\ref{sec:log} follow by separating the simple
zero of the scattering coefficient from its regular factors. This
also makes it clear why a squared spatial logarithm leaves only one
leading temporal logarithm.

For $\ell\geq1$, separate the zero in Equation~\eqref{eq:C}:
\begin{equation}
 C_\ell(a)=(a-3)D_\ell(a),\qquad
 D_\ell(a)=\frac1{a+1}
 \prod_{j=1}^{\ell-1}\frac{a-2j-3}{a+2j+1}.
 \label{eq:D}
\end{equation}
Direct evaluation gives
\begin{equation}
 D_\ell(3)=\frac{(-1)^{\ell-1}}{2L},\qquad
 \frac{D_\ell'(3)}{D_\ell(3)}
 =\frac12-\frac{H_{\ell-1}+H_{\ell+1}}2.
 \label{eq:Dvalues}
\end{equation}
The logarithmic derivative of the other factor in $\calB_\ell$ is
$\ln2+H_{2\ell+2}-H_2$, with $H_2=3/2$.
This gives Equations~\eqref{eq:Bprime} and \eqref{eq:Bsecond}.
Finally, $H_{\ell-1}+H_{\ell+1}=2H_\ell-1/L$
reduces the constant to Equation~\eqref{eq:k}.
For $\ell=0$, $\calB_0(a)=2^{a-1}$ and
$\calB_0'(3)=4\ln2$ give $k_0^{(0)}=1+\ln2$ directly.

%\bibliographystyle{scilight}
%\bibliography{references}

\small

\begin{thebibliography}{99}
 

\bibitem{Price:1972I}
Price, R.H. Nonspherical Perturbations of Relativistic Gravitational Collapse. I. Scalar and Gravitational Perturbations. \emph{Phys. Rev. D} \textbf{1972}, \emph{5}, 2419--2438. \href{https://doi.org/10.1103/physrevd.5.2419}{https://doi.org/10.1103/physrevd.5.2419}.

\bibitem{Price:1972II}
Price, R.H. Nonspherical Perturbations of Relativistic Gravitational Collapse. II. Integer-Spin, Zero-Rest-Mass Fields. \emph{Phys. Rev. D} \textbf{1972}, \emph{5}, 2439--2454. \href{https://doi.org/10.1103/physrevd.5.2439}{https://doi.org/10.1103/physrevd.5.2439}.

\bibitem{Gundlach:1993tp}
Gundlach, C.; Price, R.H.; Pullin, J. Late-time behavior of stellar collapse and explosions. I. Linearized perturbations. \emph{Phys. Rev. D} \textbf{1994}, \emph{49}, 883--889. \href{https://doi.org/10.1103/physrevd.49.883}{https://doi.org/10.1103/physrevd.49.883}. 

\bibitem{Leaver:1986gd}
Leaver, E.W. Spectral decomposition of the perturbation response of the Schwarzschild geometry. \emph{Phys. Rev. D} \textbf{1986}, \emph{34}, 384--408. \href{https://doi.org/10.1103/physrevd.34.384}{https://doi.org/10.1103/physrevd.34.384}; Erratum in \emph{Phys. Rev. D} \textbf{1988}, \emph{38}, 725. 

\bibitem{Andersson:1997}
Andersson, N. Evolving test fields in a black-hole geometry. \emph{Phys. Rev. D} \textbf{1997}, \emph{55}, 468--479. \href{https://doi.org/10.1103/physrevd.55.468}{https://doi.org/10.1103/physrevd.55.468}. 

\bibitem{Konoplya:2011qq}
Konoplya, R.A.; Zhidenko, A. Quasinormal modes of black holes: From astrophysics to string theory. \emph{Rev. Mod. Phys.} \textbf{2011}, \emph{83}, 793--836. \href{https://doi.org/10.1103/revmodphys.83.793}{https://doi.org/10.1103/revmodphys.83.793}.

\bibitem{Ching:1994bd}
Ching, E.S.C.; Leung, P.T.; Suen, W.M.; et al. Late-Time Tail of Wave Propagation on Curved Spacetime. \emph{Phys. Rev. Lett.} \textbf{1995}, \emph{74}, 2414--2417. \href{https://doi.org/10.1103/physrevlett.74.2414}{https://doi.org/10.1103/physrevlett.74.2414}. 

\bibitem{Ching:1995tj}
Ching, E.S.C.; Leung, P.T.; Suen, W.M.; et al. Wave propagation in gravitational systems: Late time behavior. \emph{Phys. Rev. D} \textbf{1995}, \emph{52}, 2118--2132. \href{https://doi.org/10.1103/physrevd.52.2118}{https://doi.org/10.1103/physrevd.52.2118}.

\bibitem{Casals:2015tail}
Casals, M.; Ottewill, A.C. High-order tail in Schwarzschild spacetime. \emph{Phys. Rev. D} \textbf{2015}, \emph{92}, 124055. \href{https://doi.org/10.1103/physrevd.92.124055}{https://doi.org/10.1103/physrevd.92.124055}. 

\bibitem{Rosato:2025tails}
Rosato, R.F.; Pani, P. Universality of late-time ringdown tails. \emph{Phys. Rev. D} \textbf{2025}, \emph{112}, 024080. \href{https://doi.org/10.1103/4yvq-57x6}{https://doi.org/10.1103/4yvq-57x6}. 

\bibitem{Horndeski:1974wa}
Horndeski, G.W. Second-order scalar-tensor field equations in a four-dimensional space. \emph{Int. J. Theor. Phys.} \textbf{1974}, \emph{10}, 363--384. \href{https://doi.org/10.1007/bf01807638}{https://doi.org/10.1007/bf01807638}.

\bibitem{Kobayashi:2019hr}
Kobayashi, T. Horndeski theory and beyond: a review. \emph{Rep. Prog. Phys.} \textbf{2019}, \emph{82}, 086901. \href{https://doi.org/10.1088/1361-6633/ab2429}{https://doi.org/10.1088/1361-6633/ab2429}. 

\bibitem{Yang:2024external}
Yang, Z.H.; Lei, Y.H.; Kuang, X.M.; et al. Perturbations of massless external fields in a special Horndeski hairy black hole. \emph{Eur. Phys. J. C} \textbf{2024}, \emph{84}, 153. \href{https://doi.org/10.1140/epjc/s10052-024-12511-4}{https://doi.org/10.1140/epjc/s10052-024-12511-4}. 

\bibitem{Kalb:1974yc}
Kalb, M.; Ramond, P. Classical direct interstring action. \emph{Phys. Rev. D} \textbf{1974}, \emph{9}, 2273--2284. \href{https://doi.org/10.1103/physrevd.9.2273}{https://doi.org/10.1103/physrevd.9.2273}.

\bibitem{Lessa:2020KR}
Lessa, L.A.; Silva, J.E.G.; Maluf, R.V.; et al. Modified black hole solution with a background Kalb--Ramond field. \emph{Eur. Phys. J. C} \textbf{2020}, \emph{80}, 335. \href{https://doi.org/10.1140/epjc/s10052-020-7902-1}{https://doi.org/10.1140/epjc/s10052-020-7902-1}. 

\bibitem{Bergliaffa:2021hairy}
Perez\textasciitilde{}Bergliaffa, S.E.; Maier, R.; Silvano, N.D.O. Hairy Black Holes from Horndeski Theory. \emph{arXiv} \textbf{2021}, arXiv:gr-qc/2107.07839. \href{https://doi.org/10.48550/arxiv.2107.07839}{https://doi.org/10.48550/arxiv.2107.07839}.

\bibitem{Arnowitt:1962hi}
Arnowitt, R.; Deser, S.; Misner, C.W. Republication of: The dynamics of general relativity. \emph{Gen. Relativ. Gravit.} \textbf{2008}, \emph{40}, 1997--2027. \href{https://doi.org/10.1007/s10714-008-0661-1}{https://doi.org/10.1007/s10714-008-0661-1}. 

\bibitem{Zhang:2024instability}
Zhang, C.; Zhu, T. Linear instability of hairy black holes in Horndeski theory. \emph{Chin. Phys. C} \textbf{2024}, \emph{48}, 075106. \href{https://doi.org/10.1088/1674-1137/ad3eff}{https://doi.org/10.1088/1674-1137/ad3eff}. 

\bibitem{Yang:2025odd}
Yang, Z.H.; Lei, Y.H.; Kuang, X.M.; et al. Gravitational odd-parity perturbation of a Horndeski hairy black hole: quasinormal mode and parameter constraint. \emph{Eur. Phys. J. C} \textbf{2025}, \emph{85}, 100. \href{https://doi.org/10.1140/epjc/s10052-025-13813-x}{https://doi.org/10.1140/epjc/s10052-025-13813-x}.

\bibitem{Koyama:2001qw}
Koyama, H.; Tomimatsu, A. Asymptotic tails of massive scalar fields in a Schwarzschild background. \emph{Phys. Rev. D} \textbf{2001}, \emph{64}, 044014. \href{https://doi.org/10.1103/physrevd.64.044014}{https://doi.org/10.1103/physrevd.64.044014}. 

\bibitem{Misner:1964je}
Misner, C.W.; Sharp, D.H. Relativistic Equations for Adiabatic, Spherically Symmetric Gravitational Collapse. \emph{Phys. Rev.} \textbf{1964}, \emph{136}, B571--B576. \href{https://doi.org/10.1103/physrev.136.b571}{https://doi.org/10.1103/physrev.136.b571}.
\end{thebibliography}
\end{document}